\documentclass[11pt,a4paper]{article}
\usepackage[T1]{fontenc}
\usepackage{lmodern,amsmath,amssymb,amsthm,booktabs,xcolor,microtype,fancyhdr}
\usepackage[left=25mm,right=25mm,top=25mm,bottom=25mm,headheight=14pt]{geometry}
\usepackage{pgfplots}
\pgfplotsset{compat=1.18}
\definecolor{burnt}{HTML}{B54524}
\usepackage{hyperref}
\definecolor{ink}{HTML}{152F47}
\definecolor{teal}{HTML}{006964}
\hypersetup{colorlinks=true,urlcolor=teal,linkcolor=teal,citecolor=teal,
  pdfauthor={Robert Stańczy and Dorota Bors},
  pdftitle={Trapping from rest for relativistic fermionic King data}}
\newtheorem{theorem}{Theorem}
\newtheorem{lemma}[theorem]{Lemma}
\newtheorem{prop}[theorem]{Proposition}
\newtheorem{cor}[theorem]{Corollary}
\newcommand{\dd}{\,\mathrm d}
\newcommand{\V}{\mathrm V}
\newcommand{\E}{\mathrm E}
\newcommand{\cD}{\mathcal D}
\newcommand{\cC}{\mathcal C}
\newcommand{\cE}{\mathcal E}
\newcommand{\dt}{\partial_t}
\newcommand{\dx}{\partial_x}
\newcommand{\sect}[1]{\section{\texorpdfstring{\color{ink}#1}{#1}}}
\newcommand{\subt}[1]{\par\medskip\noindent\textbf{\color{teal}#1}\quad}
\newcommand{\arx}[1]{\href{https://arxiv.org/abs/#1}{arXiv:#1}}
\newcommand{\doi}[1]{\href{https://doi.org/#1}{doi:#1}}
\allowdisplaybreaks
\usepackage{needspace}
\let\oldsect\sect
\renewcommand{\sect}[1]{\par\Needspace{6\baselineskip}\oldsect{#1}}
\begin{document}
\thispagestyle{plain}
\begin{center}
{\LARGE\bfseries\color{ink}Trapping from rest for relativistic fermionic King data\par}
\vspace{2mm}
{\large\color{teal}A comparison of Einstein--Vlasov and Einstein--Euler collapse\par}
\vspace{4mm}
{\large\bfseries Robert Stańczy\textsuperscript{1,*}\quad and\quad Dorota Bors\textsuperscript{2}\par}
\vspace{2mm}
{\small\textsuperscript{1}Mathematical Institute, University of Wrocław, Poland\\
\textsuperscript{2}Faculty of Mathematics and Computer Science, University of Łódź, Poland\\
\textsuperscript{*}\href{mailto:Robert.Stanczy@uwr.edu.pl}{Robert.Stanczy@uwr.edu.pl}
\enspace$\cdot$\enspace\href{mailto:Dorota.Bors@wmii.uni.lodz.pl}{Dorota.Bors@wmii.uni.lodz.pl}\par}
\end{center}

\noindent\textbf{Abstract.}
How soon can gravity distinguish a collisionless gas from a perfect fluid with the same initial stress tensor? We construct regular, asymptotically flat, time-symmetric spherical data with maximum compactness $1-\delta^2$. Both evolutions form future trapped spheres. For the cutoff Ruffini--Arg\"uelles--Rueda distribution and its moment barotrope, the kinetic crossing occurs later by a strictly positive cubic term with an error of order five. Its coefficient involves a fourth velocity moment. We compare the radii at the two marginal events along paths defined by the initial null labels. The difference is of order four and changes sign exactly once, at a path speed $3/4+O(\delta^2)$. A smooth approximation preserving three moments retains these laws and yields lower bounds for the final Bondi mass. For dilated equilibria we also compute the common initial acceleration on shrinking shells. A second family of isotropic distributions shows why the time ordering depends on the matter law.


\sect{The collapse statement}
We use $G=c=1$. Fix a local RAR state of energy density $\rho_*>0$ and pressure $p_*$. Write $w=p_*/\rho_*$ and $R_*=(8\pi\rho_*)^{-1/2}$. The family in Section~\ref{sec:data} has
\[
  \max_r\frac{2m_0(r)}r=1-\delta^2,\qquad
  r_\delta=R_*\sqrt{1-\delta^2},\qquad 0<\delta<1 ,
\]
where $r_\delta$ is the unique maximizer. The indices $\E$ and $\V$ stand for Einstein--Euler and Einstein--Vlasov. At $t=0$ the two stress tensors coincide everywhere. In the Vlasov evolution the particles have random velocities even at zero bulk velocity.
\begin{theorem}[Trapping time and kinetic delay]\label{main}
For every fixed admissible profile and fixed RAR parameters, there is a $\delta_0>0$ such that for $0<\delta<\delta_0$ both developments contain strictly future trapped round spheres. Along the observer defined below, the first vanishing of the outgoing expansion occurs at proper time
\begin{equation}\label{leading}
 \boxed{\quad\frac{\tau_i}{R_*}=\frac{2\delta}{1+w}+O(\delta^3),\qquad
 i=\E,\V .\quad}
\end{equation}
The ingoing expansion is then negative. With the slope $a$ and moment $q$ of Section~\ref{sec:mom},
\begin{equation}\label{delay}
 \frac{\tau_\V-\tau_\E}{R_*}
 =\frac{2\cD}{3(1+w)^4}\,\delta^3+O(\delta^5),\qquad
 \cD=a(1+w)(1+3w)-(5w-1)(w-q)>0 .
\end{equation}
\end{theorem}
\noindent The observer is fixed geometrically. Label the initial radial line by signed proper distance $x$ from $r_\delta$. Follow the intersections of the two future radial null rays launched from $-t$ and $t$ on that line. This specifies the same clock protocol for both evolutions.

\Needspace{7\baselineskip}\subt{The two measurements.}Theorem~\ref{pathsThm} proves the error bound in \eqref{delay} and treats $x=\xi t$ for every $0\le\xi\le1$. If $s_i(\xi)$ is the areal radius at the respective marginal event and $c_{\rm d}$ is the coefficient in \eqref{delay}, then
\[
  \frac{s_\V(\xi)-s_\E(\xi)}{R_*}
      =(\xi-3/4)c_{\rm d}\delta^4+O_{C^1}(\delta^6).
\]
In particular a later kinetic crossing entails a smaller radius for the marked observer and a larger radius on the outgoing ray. We also compute the displacement of the first marginal sphere on the prescribed slices. Theorem~\ref{smoothth} transfers the local laws to smooth kinetic data and turns the outward-ray estimate into a lower bound for the final Bondi mass.

\subt{Relation to earlier work.}Spherical collapse for collisionless matter has a substantial history \cite{Rtrap,DR,AR10,AR}. Andr\'easson and Rein give explicit trapping criteria \cite{AR10} and construct collapse close to dust \cite{AR}. For fluids, Burtscher and LeFloch \cite{BL} treat spherical data of bounded variation. An and Yu \cite{AY} obtain trapped surfaces from shear or fluid injection. The self-similar approach of Guo, Had\v zi\'c and Jang includes both Newtonian collapse \cite{GHJ} and a relativistic construction of visible singularities \cite{GHJrel}.

Had\v zi\'c, Lin and Rein \cite{HLR} compare self-gravitating kinetic and fluid matter through the linearized dynamics at equilibrium. We compare the nonlinear evolutions at matched initial stress, starting near a marginal sphere. The density and radial pressure fix the common acceleration. The second derivative of radial pressure distinguishes the models and sets the delay. Section~\ref{sec:counter} identifies a limitation of its sign. The compactness bounds for static RAR solutions \cite{BS} separate those equilibria from the regime $\delta\downarrow0$.

\subt{Connection with TOV equilibria.}Sections~\ref{dil} and~\ref{sec:shell} give initial acceleration and compactness growth for dilations of the Tolman--Oppenheimer--Volkoff (TOV) equilibria. A dilation changes total mass. Small dilations produce initial contraction. Trapping from a small perturbation of a static star remains open.
\sect{The RAR state and a strict slope inequality}\label{sec:mom}
The extended RAR model uses a truncated fermionic occupation law \cite{RAR,BS}. Use momenta in particle rest-mass units, let $u$ be the momentum magnitude and $e(u)=\sqrt{1+u^2}$. Fix $\kappa,K>0$ and $0\leq\chi<\infty$. For $H>0$ put
\[
 \Phi(y)=
 \begin{cases}
 \dfrac{1-e^{(y-1)/\kappa}}{1+\chi e^{(y-1)/\kappa}},&y<1,\\
 0,&y\geq1,
 \end{cases}
 \qquad f_H(u)=\Phi(e^{-H}e(u)).
\]
The constants are held fixed in the initial family and in the fluid equation of state. With $K$ absorbing the angular factor and $u_m=\sqrt{e^{2H}-1}$, the moments are
\begin{equation}\label{mom}
 \rho(H)=K\int_0^{u_m} f_H e\,u^2\dd u,\qquad
 p(H)=\frac K3\int_0^{u_m} f_H\frac{u^4}{e}\dd u .
\end{equation}
At any positive state set
\begin{equation}\label{qdef}
 w=\frac p\rho,\qquad a=\frac{p_H}{\rho_H},\qquad
 q=\frac{K}{15\rho}\int_0^{u_m} f_H\frac{u^6}{e^3}\dd u .
\end{equation}
Here subscripts on $p,\rho$ denote derivatives. In the time formulas we evaluate $w,a,q$ at the chosen $H_*$. In particular $q$ is a dimensionless fourth velocity moment.
\begin{lemma}\label{slope}
For $H>0$ one has $p_H=\rho+p$, $0<w<a<1/3$ and $0<q<w/5$. In particular $\cD$ in \eqref{delay} is positive.
\end{lemma}
\begin{proof}
Set $(A,B,C)=\int_0^{u_m}(u^4,u^2,1) f_H\,\dd u/e$. The cutoff term vanishes in differentiation. Using $\partial_H f_H=-(e^2/u)\partial_u f_H$ in the interior and integrating by parts gives
\[
 \rho=K(A+B),\quad p=KA/3,\quad
 p_H=\rho+p,\quad \rho_H=K(4A+5B+C),\quad
 a=\frac{4A+3B}{3(4A+5B+C)}<\frac13 .
\]
To compare $a$ and $w$, use the probability measure $\dd\mu=K f_H e\,u^2\dd u/\rho$. For $y=e^{-H}e(u)<1$ put $\ell(y)=\log\Phi(y)$. Then $\ell'<0$ and $\ell''<0$, by differentiating the logarithms of the numerator and denominator. Thus $-y\ell'(y)$ increases strictly with $u$. Differentiation of the normalized integral gives
\[
 w_H=\operatorname{Cov}_{\mu}\!\left(\frac{u^2}{3e^2},-y\ell'(y)\right)>0 .
\]
The score is integrable since $\Phi$ vanishes linearly. Strictness follows by integrating the product of the two increasing differences over $\mu\otimes\mu$. Hence $a-w=\rho w_H/\rho_H>0$. Also $q=\int (u/e)^4\dd\mu/15<w/5$. For $5w\leq1$ positivity of $\cD$ is immediate. Otherwise
\[
 \cD>w[(1+w)(1+3w)-(5w-1)]=w(2-w+3w^2)>0 .\qedhere
\]
\end{proof}
\subt{Vacuum.}Putting $u=u_m z$ in \eqref{mom} gives $\rho=H^{5/2}b(H)$, with $b$ analytic near zero and $b(0)>0$. Indeed the occupation factor is $H(1-z^2)$ times an analytic positive factor there. Thus $p\sim(2/7)H\rho$ and $a\sim2H/5$. At the other endpoint $\rho\to\infty$ by integrating over any fixed interior fraction of $u_m$. This defines $p=p(\rho)$ for all positive densities.

\sect{Initially untrapped data with a regular centre}\label{sec:data}
Choose a smooth, nonnegative shape $d(s)$, constant and positive near $s=0$, positive up to a finite edge and zero beyond, with $d^{1/5}$ smooth. Assume
\begin{equation}\label{shape}
 B(s)=\frac1s\int_0^s z^2 d(z)\dd z,\quad
 B(1)=d(1)=1,\quad B(s)<1\ (s\ne 1),\quad B''(1)<0 .
\end{equation}
Define $B(0)=0$. With $s=r/r_\delta$ prescribe
\[
 \rho_0(r)=\rho_*d(s),\qquad H_0(r)=\rho^{-1}(\rho_0(r)),\qquad
 m_0(r)=4\pi\int_0^r y^2\rho_0(y)\dd y .
\]
Take $H_0=0$ in vacuum. The kinetic initial datum is $f_{H_0(r)}$ in the orthonormal frame normal to the slice. The fluid has rest-frame energy density $\rho_0$, pressure $p(H_0)$ and normal four-velocity. Both solve the constraints with vanishing second fundamental form and
\begin{equation}\label{metric0}
 h=\frac{\dd r^2}{1-\cC_\delta(r)}+r^2\dd\omega^2,\qquad
 \cC_\delta(r)=\frac{2m_0(r)}r=(1-\delta^2)B(s) .
\end{equation}
Indeed, the momentum density vanishes and the Hamiltonian constraint reduces to $m_0'=4\pi r^2\rho_0$. The metric has a regular centre and a Schwarzschild end. The future expansions of a round sphere have opposite signs, $\pm2\sqrt{1-\cC_\delta}/r$. Time symmetry excludes any strictly trapped surface in the slice. A closed minimal surface is also impossible by tangency to a mean-convex coordinate sphere at its largest radius.

\subt{An explicit nonincreasing shape.}Let $b(s)=4/s-3$. Choose a smooth nonincreasing switch $g$ equal to one for $s\leq1/2$ and zero for $s\geq3/5$, and set
\[
 c_0=\frac{\int_0^{3/5}s^2g(s)b(s)\dd s}{\int_0^{3/5}s^2g(s)\dd s},\qquad
 d(s)=j(s)^5\{g(s)c_0+[1-g(s)]b(s)\} .
\]
Use another such switch $j$, decreasing from one to zero between $1.16$ and $1.25$. We define $d(0)=c_0$. Since $g$ decreases, $c_0$ is at least the $s^2$-weighted mean of $b$ on $[0,3/5]$, namely $7$. This exceeds $b(1/2)=5$, so the shape decreases across the transition. The signed difference $s^2 g(s)(c_0-b(s))$ changes sign once from negative to positive and has zero integral. Thus the inner replacement never increases the cumulative mass. On $[3/5,1.16]$,
\begin{equation}\label{exact}
   d(s)=4/s-3,\qquad B(s)=2s-s^2,\qquad
   r(x)=r_\delta+\delta R_*\sinh(x/R_*).
\end{equation}
Here $\dd x=\dd r/\sqrt{1-\cC_\delta}$ and $x=0$ at $r_\delta$. Up to $1.25$ the outer taper can only decrease $B$ relative to $2s-s^2$. Further out $B$ decays as $1/s$. This proves \eqref{shape}.

\subt{The cost of high compactness.}Put $\beta=\sqrt{-B''(1)/2}/R_*$. On any small fixed two-sided interval in $s$ about one, the proper length grows as $2\beta^{-1}\log(1/\delta)+O(1)$. This follows by comparison with the integral of $(\delta^2+\beta^2(r-r_\delta)^2)^{-1/2}$ using Taylor's formula. The ADM mass stays bounded while the proper integral of energy diverges. This is a strong-field construction.

\subt{Dilation of a prescribed shape.}If a density $\widehat\rho$ has its unique nondegenerate compactness maximum $\widehat C$ at $\widehat r$, then $\rho_0(r)=\widehat\rho(r/\alpha)$ rescales the maximum to $\alpha^2\widehat C$. At the old maximum, $8\pi\widehat r^2\widehat\rho(\widehat r)=\widehat C$. Taking $\alpha^2=(1-\delta^2)/\widehat C$ gives exactly the normalization above whenever the shape meets our regularity assumptions. This operation changes the total mass by $\alpha^3$.

\sect{Two evolution equations with the same initial stress}
In the radial quotient use conformal coordinates
\begin{equation}\label{conf}
 g=e^{2\lambda}(-\dd t^2+\dd x^2)+R^2\dd\omega^2,\qquad
 R(0,x)=r(x),\quad R_t(0,x)=\lambda(0,x)=\lambda_t(0,x)=0.
\end{equation}
The null coordinates $x\pm t$ are fixed by their initial values. Write $\cE,P_r,P_T$ for the normal-frame energy, radial pressure and either tangential pressure. The radial trace and angular Einstein equations give
\begin{align}
 R_{tt}-R_{xx}&=F=-\frac{e^{2\lambda}+R_t^2-R_x^2}{R}
                  +4\pi R e^{2\lambda}(\cE-P_r),\label{wave}\\
 \lambda_{tt}-\lambda_{xx}&=-F/R-8\pi e^{2\lambda}P_T .\label{wave2}
\end{align}
For example, writing $h_2$ for the quotient metric, its trace equation is
$2\Box_{h_2} R/R-2(1-|\nabla R|_{h_2}^2)/R^2=8\pi(P_r-\cE)$.
The two null constraints propagate by the contracted Bianchi identity and stress conservation. In fact the residual $Z=G-8\pi T$ has only $Z_{uu},Z_{vv}$ in null coordinates $u=t-x$, $v=t+x$. Its divergence gives $\partial_v(R^2 Z_{uu})=\partial_u(R^2 Z_{vv})=0$. This formulation, equivalent to the double-null system in \cite{DR}, is regular when $R_x$ is small.
\begin{equation}\label{theta}
 \theta_\pm=\frac{2e^{-\lambda}}R L_\pm,\quad
 L_\pm=R_t\pm R_x,\qquad
 1-\frac{2m}{R}=-e^{-2\lambda}L_+L_- .
\end{equation}

\subt{Einstein--Vlasov.}Let $z$ denote radial orthonormal momentum, $L\geq0$ squared angular momentum, and $E=\sqrt{1+z^2+L/R^2}$. The massive geodesic transport operator is
\begin{equation}\label{transport}
 \mathcal T=\dt+\frac zE\dx+
 \left(-\lambda_t z-\lambda_x E+\frac{L R_x}{E R^3}\right)\partial_z .
\end{equation}
Transport the scalar $Y$ by $\mathcal TY=0$, with $Y(0,x,z,L)=e^{-H_0(r(x))}E(0,x,z,L)$. Set $f=\Phi(Y)$. This solves the kinetic equation along characteristics and in the distributional sense across the cutoff. The local stress is
\begin{equation}\label{stress}
 (\cE,P_r,P_T)=\frac K{4R^2}\int_{\mathbb R}\int_0^\infty
      \left(E,\frac{z^2}E,\frac{L}{2R^2E}\right)\Phi(Y)\dd L\dd z .
\end{equation}
At $t=0$ this gives \eqref{mom}. No isotropic constraint is imposed at later times.

\subt{Einstein--Euler.}Adopt the curve $p=p(\rho)$ of Section~\ref{sec:mom} as an isentropic closure. For radial rapidity $\eta$, put $v_f=\tanh\eta$, $D=\dt+v_f\dx$ and $N=v_f\dt+\dx$. Here $\cE-P_r=\rho-p$ and $P_T=p$. Stress conservation gives
\begin{align}
 D\eta+NH&=-\lambda_x-v_f\lambda_t,\label{euler}\\
 DH+aN\eta&=-a\{\lambda_t+v_f\lambda_x+2(R_t+v_fR_x)/R\}.\nonumber
\end{align}
Initially $\eta=0$ and $H=H_0$. The dynamical closure is an additional choice. Static Tolman--Klein relations alone prescribe no transport law.

\sect{Uniform local evolution through the cutoff}\label{sec:local}
\begin{lemma}\label{local}
On every fixed bounded interval about $x=0$ there is a positive common time of existence, independent of sufficiently small $\delta$. There the metric and stress have uniformly bounded derivatives through total order six. On the full initial slice there are short-time developments with a $C^2$ metric and a continuous stress tensor, with a uniform time in \eqref{conf} on annuli containing the transition to vacuum. The kinetic distribution is locally Lipschitz.
\end{lemma}
\begin{proof}
On a slightly enlarged initial annulus $0<s_0\leq s\leq s_1<\infty$ the areal radius is bounded above and below. Write $\gamma=r_x$. Then
\begin{equation}\label{reg}
 r_x=\gamma,\qquad \gamma_x=-\tfrac12\cC_\delta'(r),\qquad (r,\gamma)(0)=(r_\delta,\delta).
\end{equation}
This smooth system bounds all fixed orders of spatial derivatives uniformly, even as the proper length grows. It also gives convergence on bounded $x$-intervals to $(R_*,0)$. The initial functions $H_0$ and $\sqrt{H_0}$ are smooth with uniform bounds by the vacuum expansion and the assumption on $d^{1/5}$.

\smallskip\noindent\emph{Fluid.}
Use $\zeta=\int_0^H a(h)^{-1/2}\dd h$, $c_s=\sqrt a$. The expansion at vacuum gives $\zeta=\sqrt{10H}(1+O(H))$. The functions $c_s,\rho,p$ extend smoothly across $\zeta=0$ by their power series, with $c_s=\zeta/5+O(\zeta^3)$. In \eqref{euler} the principal part on $(\eta,\zeta)$ has diagonal $D$ and off-diagonal $c_s N$. The two characteristic speeds are $(v_f\pm c_s)/(1\pm v_fc_s)$. The time matrix is positive definite, and the equation for $D\zeta$ is proportional to $\zeta$ at zero, preserving its sign. The diagonal variables $\eta\pm\zeta$ and the first-order wave variables give a smooth transport system. Local characteristic iteration yields uniform existence, as in the regularization of \cite{Rfluid}. The exterior velocity is auxiliary where the stress vanishes.

\smallskip\noindent\emph{Kinetic matter.}
On the enlarged annulus take a fixed compact momentum box containing the initial support with room to spare. Work on a slightly smaller box or extend the coefficients smoothly outside a larger box. Since $L$ is constant and $|\dot z|\leq C(1+|z|)$ for bounded metric variables, the support stays inside for a short uniform time. On this box initially
\[
  Y_L=\frac{e^{-H_0}}{2r^2 E}>c_0'>0 .
\]
This derivative controls the nonsmooth endpoint of $\Phi$. If $Y$ has bounded $C^{1,1}$ norm and $Y_L\geq c_0'/2$, the moments in \eqref{stress} are $C^{1,1}$ in $x$ with uniform bounds. Indeed, differentiating once uses the bounded piecewise smooth $\Phi'$, with no boundary term. At two positions separated by $h$, the set of $L$ for fixed $z$ where the indicator $Y<1$ differs has length at most $C|h|$. Away from that set the differentiated integrands differ by $O(|h|)$. The same estimate applies to time differences with corresponding bounds. The undifferentiated moments are Lipschitz in the sup norm of $(R,Y)$ on the box.

\smallskip\noindent\emph{Iteration.}
For clarity, let $W$ consist of $(R,\lambda)$ and their first null derivatives. Their equations are constant-speed transport equations with algebraic sources from \eqref{wave}--\eqref{stress}, including the zero-speed equations for the fields themselves. At step $n+1$ use the old sources for $W$ and the old coefficients of \eqref{transport} for the linear transport of $Y$, always with the same initial data.

\noindent
On a ball of spatial and momentum $C^{1,1}$ bounds $M$, characteristic differentiation gives
\[
 \|W^{n+1}(t)\|_{1,1}\leq C_0+t C_M,\qquad
 \|Y^{n+1}(t)\|_{1,1}\leq (C_0+t C_M)e^{tC_M}.
\]
For the latter bound, the first derivative of the flow solves the linearized characteristic equation and its Lipschitz seminorm obeys the corresponding Gronwall estimate. Here $C_0$ bounds the initial norms. Take $M>2(C_0+1)$, then decrease the time $T$ to preserve the ball, the lower bound on $Y_L$ and positivity of $R$. For successive sup norm differences $e_n$ of the two unknowns together, integration along characteristics gives
\[
 e_{n+1}(t)\leq C_M\int_0^t e_n(s)\dd s .
\]
In the transport difference the coefficient difference multiplies a uniformly bounded first derivative of $Y^n$. Thus the sequence converges uniformly and in $C^1$ on smaller compact sets by interpolation and the equations. The limit has the asserted regularity. Uniqueness follows from the same difference estimate. Conservation of kinetic stress follows by integrating the transport equation against the momentum components with the mass-shell measure, valid for Lipschitz $f$ by integration by parts. The null constraints therefore propagate, also in distributions.

\smallskip\noindent\emph{Higher regularity at positive density.}
On a fixed bounded $x$-interval the initial $H_0$ stays bounded below as $\delta\to0$. In the initial orthonormal momentum coordinates $(z,\sqrt L/r(x))$ use polar variables $(u,\mu)$, so $z=u\mu$ and $L=r(x)^2 u^2(1-\mu^2)$. The initial level $Y=1$ lies at $u=u_m(H_0)$ bounded away from zero, with $Y_u$ bounded below there. This persists for short time. The implicit function theorem gives a single integration endpoint $u_b(t,x,\mu)$ close to $u_m$, with the same finite differentiability as $Y$. The change $u=u_b v$, $0\leq v\leq1$, uses the smooth inner formula for $\Phi$ throughout. Each moment thus has order-$k$ bounds in terms of order-$k$ bounds of $Y,W$ without derivative loss. Repeating the differentiated iteration with, for example, uniform order-seven bounds and decreasing $T$ gives the stated derivatives. Only a fixed finite order is needed. Appendix~\ref{app:taylor} gives the uniform estimates on this patch.

\smallskip\noindent\emph{Completion at the centre and the end.}
The inner constant-density data are a piece of a closed homogeneous isotropic slice at rest. For the fluid, evolve its scale factor $b$ with $b(0)=1$, $\dot b(0)=0$, $\ddot b/b=-4\pi(\rho+3p)/3$ and $\dot\rho=-3(\dot b/b)(\rho+p)$. For the kinetic centre use $f(t,u)=f_{H_0(0)}(b u)$ in \eqref{mom} with the integration range rescaled. Conservation of $bu$ along homogeneous geodesics gives the same energy identity. Both are regular ODEs. At the outer end use the time-symmetric Schwarzschild development. The overlaps can be chosen strictly within the constant core and the vacuum, at a uniform initial distance from their edges. Radial null coordinates fixed by initial proper distance put all patches in the same gauge. Uniqueness on the overlaps and speeds bounded by one give a common short collar after shrinking the patches. At the centre the null labelling uses reflection. At infinity the exterior is uniformly away from its Schwarzschild radius. This proves the lemma.
\end{proof}
\subt{Why uniformity matters.}For a separate existence time $T_\delta$ at each initial state it would still be necessary to show that trapping occurs before $T_\delta$. The regular system \eqref{reg} and the preceding estimates allow the crossing time to tend to zero within a common interval.

\sect{The outgoing expansion changes sign}\label{sec:time}
The choice of initial proper distance is essential for estimating the delay. At $t=0$, equations \eqref{wave} and \eqref{reg} yield
\begin{equation}\label{accel}
 R_{tt}(0,x)=-\frac{m_0(r)}{r^2}-4\pi r\,p_0(r)=:-A_\delta(x),
 \qquad p_0(r)=p(H_0(r)).
\end{equation}
Indeed, $r_{xx}=m_0/r^2-4\pi r\rho_0$ and $1-r_x^2=2m_0/r$. At the distinguished sphere,
\begin{equation}\label{A}
 A_\delta(0)=\sqrt{1-\delta^2}\,A,\qquad A=\frac{1+w}{2R_*},\qquad
 A_\delta'(0)=O(\delta).
\end{equation}
The derivative estimate follows by multiplying the bounded areal derivative by $r_x(0)=\delta$. Formula \eqref{accel} describes the chosen geometrical coordinates. A fluid element may have additional acceleration due to pressure gradients.

\subt{Time symmetry.}For Euler, time reversal changes the sign of $\eta$. For Vlasov it changes $z$ to $-z$. Uniqueness and the initial isotropy imply that $R,\lambda$ are even in $t$ in both systems. Put $J_i(x)=\partial_t^4 R_i(0,x)$. Lemma~\ref{local} and the bounds in Section~\ref{app:jets} give
\begin{align}
 L_{+,i}(t,x)
  &=\gamma(x)-A_\delta(x)t-\tfrac12 A_\delta'(x)t^2
       +\tfrac16 J_i(x)t^3+O(t^4),\label{Lexp}\\
 L_{-,i}(t,x)
  &=-\gamma(x)-A_\delta(x)t+\tfrac12 A_\delta'(x)t^2
       +\tfrac16 J_i(x)t^3+O(t^4).\nonumber
\end{align}
At $x=0$ and $t=O(\delta)$ the outgoing expression is $\delta-At+O(\delta^3)$ with derivative $-A+O(\delta^2)$. It is positive initially and negative at $t=2\delta/A$ for small $\delta$. Its first zero $t_i$ is unique on this interval and satisfies
\[
 t_i=\frac{\delta}{A}+O(\delta^3),\quad
 L_{-,i}(t_i,0)=-2\delta+O(\delta^3),\quad
 \tau_i=\int_0^{t_i}e^{\lambda_i(t,0)}\dd t=t_i+O(\delta^3).
\]
The two expansions are strictly negative just after the crossing. This proves \eqref{leading} and the trapping assertion. The radius at crossing also satisfies
\begin{equation}\label{loss}
  \frac{r_\delta-R_i(t_i,0)}{R_*}
     =\frac{\delta^2}{1+w}+O(\delta^4).
\end{equation}
In particular the crossing occurs at positive radius with regular stress.

\subt{A time-dependent compactness law.}For bounded $\sigma$ set $\tau=R_*\delta\sigma$. Multiplying the expansions in \eqref{Lexp} and using \eqref{theta} gives, along this observer,
\begin{equation}\label{cprofile}
 \boxed{\quad \frac{2m}{R}(\tau,0)
 =1+\delta^2\left[\frac{(1+w)^2}{4}\sigma^2-1\right]+O(\delta^4).\quad}
\end{equation}
For each fixed $\sigma>2/(1+w)$ the sphere is future trapped for every sufficiently small $\delta$. This uses the sign of $R_t$ as well as the size of the compactness.

\sect{Why the kinetic crossing occurs later}\label{sec:compare}
On bounded $x$-intervals the initial data converge with their spatial derivatives to the spatially homogeneous product geometry $\dd x^2+R_*^2\dd\omega^2$, with $\rho_*=(8\pi R_*^2)^{-1}$. This limit is local. For the time derivatives at zero one can simply insert the limiting data into the differentiated evolution equations. Lemma~\ref{local} justifies the uniform Taylor remainder. In particular \eqref{wave}--\eqref{wave2} give the following initial accelerations of the radial and tangential length factors $b_1=e^\lambda$, $b_2=b_3=R/R_*$:
\[
 h_1=b_1''(0)=\frac{1-w}{2R_*^2},\qquad
 h_2=h_3=-\frac{1+w}{2R_*^2},\qquad
 h_\Sigma=\sum_j h_j=-\frac{1+3w}{2R_*^2}.
\]
Initially $b_j=1$, $b_j'=0$, so second derivatives in conformal and proper time agree. Both energy densities have $\cE''(0)=-(\rho_*+p_*)h_\Sigma$. In the homogeneous fluid this follows by stress conservation. In the kinetic case it follows directly from the integral below. The fluid has
\begin{equation}\label{pE}
 P_{r,\E}''(0)=\frac{\rho_*}{2R_*^2}a(1+w)(1+3w).
\end{equation}

\subt{Collisionless radial pressure.}
For initial orthonormal momentum $k=(k_1,k_2,k_3)$, write $\dd\nu=K f_{H_*}(|k|)\dd^3 k/(4\pi)$. In the product metric, radial covariant momentum and squared angular momentum are conserved. With $V_b=b_1 b_2 b_3$ and $E_b=(1+\sum_j k_j^2/b_j^2)^{1/2}$ this gives
\[
 \cE_\V=V_b^{-1}\int E_b\dd\nu,\qquad
 P_{r,\V}=V_b^{-1}\int \frac{k_1^2}{b_1^2 E_b}\dd\nu .
\]
By initial isotropy, $\int k_1^4/E_1^3\dd\nu=3\rho_*q$ and
$\int k_1^2 k_2^2/E_1^3\dd\nu=\rho_*q$, where $E_1=\sqrt{1+|k|^2}$. These use the spherical averages $1/5$ and $1/15$. Differentiation gives
\begin{align}
 P_{r,\V}''(0)&=-(h_\Sigma+2h_1)p_*+(3h_1+2h_2)\rho_*q\nonumber\\
 &=\frac{\rho_*}{2R_*^2}(5w-1)(w-q).\label{pV}
\end{align}
In particular, at $w<1/5$ the initial second derivative of radial kinetic pressure in this limit is negative even as the energy density increases.

\subt{The delay.}For each $\delta$ the two metrics and their second time derivatives agree at $t=0$ as functions of $x$. Differentiating \eqref{wave} twice, all geometric terms cancel in the difference, including $\partial_x^2R_{tt}$. In the limit the energy derivatives cancel as well. Hence, uniformly for bounded $x$,
\begin{equation}\label{jump}
 J_\V-J_\E\longrightarrow
 -4\pi R_*\left(P_{r,\V}''-P_{r,\E}''\right)=\frac{\cD}{4R_*^3}.
\end{equation}
Subtract \eqref{Lexp} at $t=t_\E,x=0$ and divide by the negative outgoing derivative with its sign reversed. This gives
$t_\V-t_\E=\cD\,\delta^3/(24R_*^3 A^4)+o(\delta^3)$.
Since $\lambda_\V-\lambda_\E=O(t^4)$ at equal times, the same difference holds for proper times to this order. Lemma~\ref{slope} proves the strict sign. Theorem~\ref{pathsThm} below supplies the fifth-order remainder and completes the proof of Theorem~\ref{main}.

\sect{Time and radius at the marginal sphere}\label{paths}
Which radius should be compared when the two clocks disagree? The conformal chart gives a one-parameter family of prescriptions using only the initial slice and its radial null rays. For $0\le\xi\le1$ let $t_i(\xi)$ be the first zero of $L_{+,i}$ on $x=\xi t$ and let $s_i(\xi)=R_i(t_i(\xi),\xi t_i(\xi))$. We write $\Delta$ for Vlasov minus Euler. In particular, $\Delta s$ compares two distinct marginal events. The path $\xi=0$ is the marked observer, while $\xi=1$ is the outgoing light ray from the initial maximum. Set
\[
 c_{\rm d}=\frac{2\cD}{3(1+w)^4}.
\]
\begin{theorem}[A unique path of equal marginal radii]\label{pathsThm}
For the data of Sections~\ref{sec:mom} and~\ref{sec:data}, the crossings exist for small $\delta$ and
\begin{align}
 t_i(\xi)/R_* &= 2\delta/(1+w)+O(\delta^3),&
 \Delta t(\xi)/R_* &= c_{\rm d}\delta^3+O(\delta^5), \label{timings}\\
 (s_i(\xi)-r_\delta)/R_* &=\frac{2\xi-1}{1+w}\delta^2+O(\delta^4),\label{radii}\\
 \Delta s(\xi)/R_* &= (\xi-\tfrac34)c_{\rm d}\delta^4+O(\delta^6).\label{radiusgap}
\end{align}
The errors are uniform in $C^1([0,1])$. Exactly one $\xi_\delta$ gives equal radii and $\xi_\delta=3/4+O(\delta^2)$. In particular the kinetic marginal radius is smaller on the marked observer and larger on the outgoing ray.

For $0\le\xi<1$, the proper-time difference divided by $R_*\sqrt{1-\xi^2}$ equals $c_{\rm d}\delta^3+O(\delta^5)$. On the outgoing ray the affine-parameter difference divided by $R_*$ obeys the same law, with $\dd t/\dd\lambda_{\rm aff}=1$ initially.
\end{theorem}

\begin{proof}
Use $R_*=1$ until the last step. Write
\[
 A=(1+w)/2,\qquad
 G=\tfrac12(1-w-a d'(1)),\quad \beta^2=-B''(1)/2,\qquad
 J_i^0=\lim_{\delta\downarrow0}J_i(0).
\]
Thus $A_\delta'(0)=-G\delta$ by \eqref{accel}. Here and below a prime on $A_\delta$ denotes an $x$ derivative. We first establish the following expansion on each fixed bounded rectangle in $(u,y)$:
\begin{align}
 R_i(\delta u,\delta y)&=r_\delta+\delta^2 f(u,y)+\delta^4 g_i(u,y)+O_{C^3}(\delta^6),\label{joint}\\
 f(u,y)&=y-Au^2/2,\nonumber\\
 g_i(u,y)&=\frac{\beta^2y^3}{6}+
               \frac12\left(\frac A2+Gy\right)u^2+\frac{J_i^0}{24}u^4.\nonumber
\end{align}
Only the \emph{initial derivatives} need smooth dependence on $\delta$. Indeed, extend \eqref{reg} locally to signed $\delta$ using $r_x(0)=\delta$ and the even value $r_\delta$. Then $r_{-\delta}(x)=r_{\delta}(-x)$, where the subscript in this identity denotes the family of initial functions. The recursion obtained by differentiating the equations at $t=0$ is smooth in this parameter. For the kinetic moments, use the fixed integration domain in Appendix~\ref{app:taylor}. Reflection of $x$ also reverses $z$ and $\eta$, hence
\[
 \partial_t^j\partial_x^k R_{i,-\delta}(0,0)=
 (-1)^k\partial_t^j\partial_x^k R_{i,\delta}(0,0).
\]
The odd $j$ derivatives vanish by time symmetry. This is an identity of the recursively computed coefficients and requires no negative-$\delta$ global solution.

Expand first in $(t,x)$ through total degree five. For each scaled derivative of order $l\le3$, Taylor's formula applied directly to the derivative through degree $5-l$ bounds the remainder by $C\delta^l\delta^{6-l}$, by Lemma~\ref{local}. Expanding the coefficients in $\delta$ leaves only even total degrees. At $\delta=0$ all positive spatial derivatives of the initial metric and its time derivatives vanish by homogeneity. The remaining terms follow from $r_{xx}(0)=0$, $r_{xxx}(0)=\beta^2\delta$, \eqref{A} and $A_\delta'(0)=-G\delta$. This proves \eqref{joint}.

Put $P_i=(\partial_u+\partial_y)g_i$. It follows that
\begin{equation}\label{rootnormal}
 \delta^{-1}L_{+,i}(\delta u,\delta y)
 =1-Au+\delta^2P_i(u,y)+O_{C^2}(\delta^4).
\end{equation}
Along $y=\xi u$ the left hand side has $u$ derivative $-A+O(\delta^2)$ and changes sign before $2/A$. The other null factor divided by $\delta$ is $-1-Au+O(\delta^2)$. With $u_0=1/A$, the simple root satisfies
\[
 u_i(\xi)=t_i(\xi)/\delta=u_0+\delta^2 P_i(u_0,\xi u_0)/A+O_{C^1}(\delta^4).
\]
Indeed the derivative of the root is $O(\delta^2)$ by implicit differentiation of \eqref{rootnormal}, so substituting $u_0$ in the correction costs $O_{C^1}(\delta^4)$ after multiplication by $\delta^2$. By \eqref{jump}, $\Delta J^0=\cD/4$, so $\Delta P(u_0,\xi u_0)/A=c_{\rm d}$. This proves \eqref{timings}.

In \eqref{joint} the leading displacement is $\delta^2 f(u_0,\xi u_0)$. At order four we have
\[
 \delta^{-4}\Delta s(\xi)
 =\underbrace{(\xi-Au_0)c_{\rm d}}_{\text{change of crossing time}}
  +\underbrace{\Delta J^0 u_0^4/24}_{\text{change at equal coordinates}}
  +O_{C^1}(\delta^2)
 =(\xi-\tfrac34)c_{\rm d}+O_{C^1}(\delta^2).
\]
Thus $\partial_\xi\Delta s>0$ for small $\delta$, and the endpoint signs are opposite. The remainder estimate gives the stated location of the zero.

For the last claims integrate $e^{\lambda_i}$ along a timelike path after removing its constant factor $\sqrt{1-\xi^2}$. The radial null geodesic equation gives $\dd\lambda_{\rm aff}=e^{2\lambda_i(t,t)}\dd t$ on the outward ray. The integrands are $1+O(t^2)$ and differ by $O(t^4)$ on the common time interval, since the initial second time derivatives of $\lambda_i$ agree. Integrating up to the earlier crossing and then over the $O(\delta^3)$ gap gives an error $O(\delta^5)$. Multiplication by $R_*$ restores units.
\end{proof}

\subt{Two different signs.}The common displacement from the starting sphere changes sign to leading order at $\xi=1/2$. The comparison between matter models changes sign near $3/4$. The first formula is a balance between contraction and outward displacement. In the second, the positive contribution $c_{\rm d}/4$ at equal coordinates competes with the shift in the time of measurement. Neither comparison orders the event horizons.

\sect{The first marginal sphere on the chosen slices}\label{sec:first}
Let $T_i$ be the earliest nonnegative conformal time at which a round sphere is marginal in the development, and $x_i$ its location. We measure the time of this slice on the marked worldline by $\widehat\tau_i=\int_0^{T_i}e^{\lambda_i(t,0)}\dd t$. The choice of slices is part of the statement.
\begin{prop}[A common inward shift]\label{first}
Use $\bar A=(1+w)/2$, $\bar\beta^2=-B''(1)/2$ and $G$ as above. Under \eqref{shape} the first sphere is unique for each model, and
\begin{align}
 x_i/R_*&=-\frac{G}{\bar A\bar\beta^2}\delta+O(\delta^3),\\
 (\widehat\tau_i-\tau_i)/R_*&=-\frac{G^2}{2\bar A^3\bar\beta^2}\delta^3+O(\delta^5),&
 (\widehat\tau_\V-\widehat\tau_\E)/R_*&=c_{\rm d}\delta^3+O(\delta^5).
\end{align}
In particular the first sphere lies strictly inside the marked worldline in this chart.
\end{prop}
\begin{proof}
Take $R_*=1$ so $\bar A=A$ and $\bar\beta=\beta$. Up to time $C\delta$ with $C>2/A$, the homogeneous central patch stays untrapped by regularity and its explicit scale factor, and the distant Schwarzschild end stays in $R>2M$. On the intervening annulus Lemma~\ref{local} gives $L_\pm=\pm\gamma(x)+O(\delta)$. At any possible zero, $\gamma=O(\delta)$, so $|r-r_\delta|=O(\delta)$ by \eqref{shape}. Since $\gamma\ge\delta$, integration of $\dd x=\dd r/\gamma$ places all such points in a fixed bounded $x$-interval.

There the first variation of \eqref{reg} solves $v''=\beta^2v$, $v(0)=0$, $v'(0)=1$. Thus $\gamma=\delta\cosh(\beta x)+O_{C^2}(\delta^2)$ and $A_\delta=A+O_{C^2}(\delta)$. The ingoing factor stays negative. Enlarging the fixed multiple of $\delta$ for the root calculation if necessary, the outgoing root graph $t=h_i(x)$ obeys
\[
 h_i(x)=\delta\cosh(\beta x)/A+O_{C^2}(\delta^2).
\]
This follows by implicit differentiation as detailed in Appendix~\ref{app:taylor}. Strict convexity gives a unique interior minimum with $x_i=O(\delta)$.

On this smaller scale \eqref{rootnormal} gives
\[
 h_i(\delta y)/\delta=u_0+\frac{\delta^2}{A}
 \left(\tfrac12\beta^2y^2+G u_0 y+\tfrac A2 u_0+
              \tfrac G2u_0^2+J_i^0 u_0^3/6\right)+O_{C^1}(\delta^4).
\]
Minimizing this quadratic with the derivative error shown proves the location and yields
$T_i-h_i(0)=-G^2\delta^3/(2A^3\beta^2)+O(\delta^5)$. The lapse is $1+O(\delta^2)$ over that interval. Subtract the two proper-time identities and use Theorem~\ref{pathsThm}. Finally $B''(1)=2+d'(1)<0$, so $G>0$.
\end{proof}
\subt{Physical units.}For physical energy density $\epsilon_*$, one has $R_*=c^2/\sqrt{8\pi G\epsilon_*}$, $w=P_*/\epsilon_*$ and $\delta^2=1-\max_r 2Gm_0(r)/(rc^2)$ with $m_0$ in mass units. In seconds the leading time is $2R_*\delta/[c(1+w)]$, and $R_*/c$ multiplies the dimensionless delay. The remainder depends on the chosen shape and microscopic parameters.

\sect{Dependence of the sign on the occupation law}\label{sec:counter}
The strict slope inequality for RAR entered only the sign argument. A decreasing isotropic occupation by itself leaves room for the opposite ordering, even if the fluid pressure is always obtained by eliminating the enthalpy in the same moment family.

\begin{prop}[Reversal for a two-scale occupation]\label{reverse}
There exist continuous, strictly decreasing occupations on $[0,1]$, smooth up to $1$ from the left, taking values in $[0,1]$ and vanishing linearly at $1$, for which the associated barotrope has $0<a<1/3$ everywhere and $\cD<0$ at some positive state. The Vlasov crossing then precedes the Euler crossing for small $\delta$.
\end{prop}
\begin{proof}
Start with the RAR law $\Phi$ and choose $H_*$ so large that $w_*>1/5$. Indeed $w\to1/3$ by the change of variables $y=e^{-H}e(u)$ in \eqref{mom} and dominated convergence. Write $y_*=e^{-H_*}$ and choose a smooth nonincreasing $\theta$ equal to one on $(-\infty,1]$ and zero on $[2,\infty)$. For a fixed small parameter $\nu>0$ use
\[
 \Phi_\nu(y)=\frac{\Phi(y)+\nu^{-1}\theta((y/y_*-1)/\nu)}
                         {1+\nu^{-1}}, \qquad y_*(1+2\nu)<1 .
\]
Extend by zero for $y\ge1$. The constant denominator cancels in $w,a,q$. At $H_*$ the extra term in the numerator is supported on $u=O(\sqrt\nu)$ and is $\nu^{-1}$ for $e(u)\le1+\nu$. Its contributions to the integrals $A,B,C$ of Lemma~\ref{slope} are respectively $O(\nu^{3/2})$, $O(\nu^{1/2})$ and comparable to $\nu^{-1/2}$. Its contribution to the fourth moment numerator is $O(\nu^{5/2})$. Thus $w_\nu\to w_*$, $q_\nu\to q_*$, whereas $a_\nu\to0$ by the integral formula for the slope. For each fixed $\nu$, that same formula gives $0<a_\nu<1/3$ at every positive state. Consequently
\[
 \cD_\nu\longrightarrow -(5w_*-1)(w_*-q_*)<0 .
\]
Fix such a $\nu$ before taking $\delta$ small and use the scale $R_*$ of the modified state. Near the upper cutoff the law is a constant multiple of the RAR law, so the vacuum regularization is unchanged. The interior formulas, local construction and calculation through \eqref{jump} use no lower bound $a>w$. They give the same signed coefficient in \eqref{delay}, now negative.
\end{proof}
\sect{Smooth kinetic data and the final Bondi mass}\label{smooth}
The sharp cutoff is only Lipschitz on phase space. To connect the local calculation to the smooth Einstein--Vlasov continuation theory, we smooth the initial data while preserving the moments in the comparison. We identify initial data by equal areal radii and orthonormal momenta.

\begin{theorem}[Three matched moments and a mass bound]\label{smoothth}
For each fixed shape in \eqref{shape} there are constants $\varepsilon_0,\delta_0,\eta>0$. For $0<\varepsilon<\varepsilon_0$ and $0<\delta<\delta_0$ there exist smooth isotropic, compactly supported, initially untrapped kinetic data $f_{0,\varepsilon}$ with zero extrinsic curvature and
$\|f_{0,\varepsilon}-f_0\|_\infty\le C\varepsilon$. They have the same initial $\rho,p,\rho q$ and the same metric as the sharp data on $0\le r\le (1+2\eta)r_\delta$. The conclusions of Theorem~\ref{pathsThm} hold uniformly for their evolution compared with the original Euler fluid, with the same $c_{\rm d}$.

Their maximal Einstein--Vlasov developments have a black hole and complete future null infinity in the sense of \cite{D,DR}. If $M_f$ denotes the final Bondi mass, the ray from the initial maximum gives
\begin{equation}\label{bondi}
 2M_f/R_*\ \ge\ s_{\V,\varepsilon}(1)/R_*
 \ \ge\ 1+\frac{1-w}{2(1+w)}\delta^2-C\delta^4 .
\end{equation}
An outgoing ray starting farther out gives the additional bound
\begin{equation}\label{collar}
 2M_f/R_*\ \ge\ (1+\eta)\sqrt{1-\delta^2}.
\end{equation}
Here $\eta$ may depend on the profile and microscopic parameters.
\end{theorem}

\begin{proof}
\emph{Restoring the moments.}
Choose $h>0$ and $\eta_0>0$ such that $H_0\ge2h$ on $s=r/r_\delta\le1+2\eta_0$, independently of $\delta$. Write $\Phi_\varepsilon(y)=\Phi(y)\psi((1-y)/\varepsilon)$, where $\psi$ is smooth, nondecreasing, zero up to $1$ and one from $2$ onwards. For any isotropic occupation $F$ let
\[
 {\cal M}(F)=K\int_0^\infty F(u)e(u)u^2
       (1,v^2/3,v^4/15)^{\mathsf T}\dd u,\qquad v=u/e(u).
\]
Choose nonzero nonnegative smooth bumps $b_1,b_2,b_3$ supported in three disjoint, strictly ordered compact intervals in $(0,u_m(h))$. The matrix $M$ with columns $\mathcal M(b_j)$ is invertible. Multilinearity writes its determinant as an integral of a positive multiple of the Vandermonde product $\prod_{j<k}(v_k^2-v_j^2)$ against positive weights.

Write $F_{\varepsilon,H}(u)=\Phi_\varepsilon(e^{-H}e(u))$, and let $d_\varepsilon(H)=\mathcal M(f_H-F_{\varepsilon,H})$. For $h\le H\le\max H_0$ all fixed $H$ derivatives of this deficit are $O(\varepsilon^2)$. In the variable $y=e^{-H}e(u)$ the difference is supported on $[1-2\varepsilon,1]$, has height $O(\varepsilon)$ and multiplies smooth weights away from $u=0$. Choose a smooth $0\le\chi_0\le1$, equal to zero for $H\le h$ and to one for $H\ge 2h$. Prescribe
\begin{equation}\label{match}
 f_{0,\varepsilon}=F_{\varepsilon,H_0}+
   \chi_0(H_0)\sum_{j=1}^3 (M^{-1}d_\varepsilon(H_0))_j b_j .
\end{equation}
Extend the correction by zero below $h$. On its supports the underlying occupation stays uniformly inside $(0,1)$, so the signed corrections preserve these bounds for small $\varepsilon$. Elsewhere the occupation lies in $[0,1]$. It is smooth through zero momentum, the centre and the vacuum boundary. Its moment vector differs from the original by $-(1-\chi_0)d_\varepsilon$. In particular the density cannot increase. Recomputing the metric by \eqref{metric0} preserves the compactness gap globally and leaves the metric unchanged through $s=1+2\eta_0$.

\emph{Uniform estimates.}
On the positive-density collar transport the correction in \eqref{match} as an additional scalar by \eqref{transport}. Its initial derivatives of each fixed order are uniformly bounded. For the main term $\Phi_\varepsilon(Y)$, direct differentiation of the switch at high order would give nonuniform estimates. Instead add to the sharp moment the expression
\[
 \int \left(\int_{\{Y\le q'\}} W\,\dd L\dd z\right)
          \big(-\dd(\Phi_\varepsilon-\Phi)(q')\big),
\]
where $W$ is the corresponding weight in \eqref{stress}. This identity follows by integrating the difference from $Y$ to infinity. The signed measure is supported in $[1-2\varepsilon,1]$ and has total variation $O(\varepsilon)$ by the uniform Lipschitz bound. Throughout that interval the endpoint construction in Appendix~\ref{app:taylor} applies to $Y^\sharp=q'$ with the same positive derivative bound. Thus the inner integrals have the required order-seven estimates on a fixed ball, uniformly in $q'$. The sup norm difference estimates use the common Lipschitz bound directly. The iteration in Lemma~\ref{local} therefore gives the same mixed derivative bounds uniformly in $\varepsilon$. For fixed $\varepsilon$ smoothness persists on this patch by differentiating the equations further, since the highest derivatives enter linearly with lower-order coefficients.

The estimates apply in a fixed proper-distance neighbourhood of the maximum and also in fixed-size neighbourhoods of points $1\le s\le1+\eta_0$ after reducing their width. Indeed \eqref{reg} and $|\gamma|\le1$ give uniform initial bounds and leave a positive margin from the edges of the collar. At the maximum the time-derivative recursion used in \eqref{joint} retains uniform parameter derivatives, by the same level-set argument applied to the initial coefficients. The homogeneous pressure calculation \eqref{pV} uses exactly the three preserved moments. Thus the coefficients of \eqref{joint} and the conclusions of Theorem~\ref{pathsThm} are unchanged. Only the original Euler law is used for $a$.

\emph{From local trapping to mass.}
By uniqueness and finite propagation the patches are contained in the maximal development of the smooth data. The strict trapping just beyond the marginal point gives the global conclusion by \cite[Section 12]{DR} and \cite[Theorem 1]{D}. Go from the initial slice along the ingoing null line through the marginal event. The ingoing derivative is negative by the null constraint and its initial sign. The first zero of the outgoing derivative on this segment therefore has radius at least the radius of the event. This first zero belongs to the outermost apparent horizon $\mathcal A'$ of \cite[Section 5.1]{D}. By \cite[Lemma 2]{D} its radius is at most $2M_f$. Applying this to $\xi=1$ in \eqref{radii} proves \eqref{bondi}.

Finally take $R_*=1$ and start the outward ray at $s=1+\eta$, $0<\eta<\eta_0$. With affine parameter normalized as in Theorem~\ref{pathsThm} its initial derivative of radius is
\[
 \sqrt{1-(1-\delta^2)B(1+\eta)}\le C_1(\eta+\delta).
\]
For its tangent $k$ the null equation reads $R''=-4\pi R\,T(k,k)$, with primes denoting affine derivatives. Initially $T(k,k)=\rho_0+p_0$ is bounded below by a positive constant throughout the collar. The uniform estimates just proved keep $R''\le-c_1<0$ on a common affine interval $[0,l_0]$. Choose $\eta$ and then $\delta_0$ small enough that $C_1(\eta+\delta_0)<c_1l_0$. The radius increases until the first marginal point and hence is at least $(1+\eta)r_\delta$ there. The same ingoing-line argument proves \eqref{collar}.
\end{proof}

\subt{Scope of the bounds.}For a fixed shape, \eqref{collar} is stronger for sufficiently small $\delta$. The explicit coefficient in \eqref{bondi} describes what the distinguished ray alone detects, independently of the shape. Uniform convergence of the initial occupations does not imply convergence of event horizons or completeness of null infinity for the sharp cutoff. For any exact development satisfying the full hypotheses of \cite[Theorem 1]{D}, the same ingoing-line argument gives the corresponding bound from its own marginal sphere.
\sect{Initial collapse of a dilated TOV profile}\label{dil}
A separate calculation gives information even for a small dilation. Take a regular, finite-radius TOV solution of the same barotrope. A hat denotes this equilibrium and $s$ here denotes its areal radius. Put
\[
 \widehat C=\frac{2\widehat m}s,\qquad
 \widehat A=\frac{\widehat m}{s^2}+4\pi s\widehat p,\qquad
 \widehat H'=-\frac{\widehat A}{1-\widehat C}.
\]
Prescribe $H_0(r)=\widehat H(r/\alpha)$, $r=\alpha s$, at rest with the time-symmetric constraint metric. Then $m_0(\alpha s)=\alpha^3\widehat m(s)$ and $\cC_0(\alpha s)=\alpha^2\widehat C(s)$. Take $1<\alpha<1/\sqrt{\max\widehat C}$. We first consider only interior points.

\begin{prop}[Inward motion and increasing compactness]\label{dilation}
At each $s>0$ with $\widehat\rho(s)>0$, follow the unit timelike energy eigenvector of the stress tensor, using its proper time $\xi$. For both dynamics,
\begin{align}
 \frac{\dd^2 R}{\dd\xi^2}(0)&=
 -\frac{\alpha^2-1}{\alpha}\,
       \frac{\widehat A(s)}{1-\widehat C(s)}<0,\label{onset}\\
 \frac{2m}{R}(\xi)&=\alpha^2\widehat C(s)
   +\frac{(\alpha^2-1)\widehat A(s)^2}{1-\widehat C(s)}\,\xi^2+O(\xi^4).\label{growth}
\end{align}
The statement is local in the positive-density interior. It makes no boundary regularity assumption at the TOV surface.
\end{prop}
\begin{proof}
The energy frame is the fluid velocity for Euler and is well defined near the initial isotropic state for Vlasov since $\rho+p>0$. It has zero energy flux. Initially its radial acceleration component in the orthonormal frame is $-p_x/(\rho+p)=-H_x$ by the radial projection of stress conservation. In the kinetic case the spatial derivatives of the anisotropic stress vanish initially since this stress is zero on the whole initial slice. Thus \eqref{accel} gives
\[
 \ddot R(0)=R_{tt}(0,x)-r_x H_x
 =-\alpha\widehat A-(1-\alpha^2\widehat C)\widehat H'/\alpha .
\]
This proves \eqref{onset}. Along this frame the spherical mass balance is
$\dot m=-4\pi R^2 p_{\rm rad}\dot R$, with $p_{\rm rad}$ in the energy frame. It follows by differentiating $m=R(1-|\nabla R|^2)/2$ and using the quotient Einstein equations. Hence at rest
\[
 (2m/R)^{\displaystyle\cdot\cdot}(0)
 =-(8\pi r p_0+2m_0/r^2)\ddot R(0)=-2\alpha\widehat A\,\ddot R(0).
\]
Time reflection removes the odd powers, proving \eqref{growth}. The local argument in Lemma~\ref{local} applies on every compact subannulus of the positive interior.
\end{proof}
\subt{From onset to trapping.}Choose an interior maximizer $s_m$ of $\widehat C$, with value $C_m$. Such a point exists since compactness increases near the centre and decreases at the vacuum surface. Put $\alpha=\sqrt{(1-\delta^2)/C_m}$. Then $8\pi s_m^2\widehat\rho(s_m)=C_m$ and $\alpha s_m=r_\delta$. To obtain global data of the regularity used above, flatten a tiny central ball by the weighted-mean replacement of Section~\ref{sec:data}, preserving enclosed mass outside it, and taper the density smoothly to zero inside the old surface, beyond $s_m$. Monotonicity ensures neither change increases compactness. The profile near the maximizer and its enclosed mass are unchanged. The observer proof in Sections~\ref{sec:time}--\ref{sec:compare} uses only stationarity of compactness there, so it still applies for multiple or degenerate maxima. The earliest-slice assertion uses \eqref{shape}.

\sect{Initial acceleration on shrinking shells}\label{sec:shell}
The radiation profile with compactness $3/7$ occurs in the high-density
analysis of relativistic steady states \cite{HLR}. We need its approximation
on shells whose radii shrink at an arbitrary intermediate rate. Put
\[
 a_0=\frac{3}{56\pi},\qquad I_3=\int_0^1\Phi(y)y^3\dd y,\qquad
 \ell=\sqrt{\frac{a_0}{K I_3}},\qquad \varepsilon_c=\ell e^{-2H_c}.
\]
\begin{cor}[A common shell law]\label{cor:shell}
Dilate regular RAR equilibria of central enthalpy $H_c$ as in
Section~\ref{dil}. For fixed $1<\alpha<3/\sqrt8$ the initial data are
untrapped. If $\varepsilon_c/s_c\to0$ and $s_c/\ell\to0$ as $H_c\to\infty$,
then at the initial radius $\alpha s_c$ both evolutions satisfy
\begin{equation}\label{eq:shell}
 s_c\,\frac{\dd^2R}{\dd\xi^2}(0)\longrightarrow
 -\frac{\alpha^2-1}{2\alpha},\qquad
 s_c^2\,\frac{\dd^2(2m/R)}{\dd\xi^2}(0)\longrightarrow
 \frac{2(\alpha^2-1)}7 .
\end{equation}
Here $\xi$ is proper time in the energy frame.
\end{cor}
\begin{proof}
\emph{Uniform compactness gap.}
Write $Y=\sqrt{1-\widehat C}$, $N=e^{-\widehat H}$ and
$\mu=\widehat m/s^3$. The density decreases, so $\mu'\le0$.
Differentiating the hydrostatic equations gives
$(YN'/s)'=N\mu'/Y$. Consequently
\[
 N(s)>N(s)-N(0)\ge
 \frac{N(s)(\mu(s)+4\pi\widehat p(s))}{Y(s)}
 \int_0^s\frac{v\dd v}{\sqrt{1-2\mu(s)v^2}}
 \ge N(s)\frac{1-Y(s)}{2Y(s)} .
\]
Thus $\widehat C<8/9$ throughout, also outside by vacuum decay.
The dilation multiplies compactness by $\alpha^2$.

For completeness, the centre construction below gives the regular
solution for high $H_c$. The gap allows continuation until $\widehat H=0$.
If $\widehat H$ stayed positive for all $s$, its limit would vanish
by the compactness bound. Integrating the hydrostatic equation would
give $\widehat H(s)\ge\widehat m(s)/s$. The vacuum expansion would imply
$\widehat m'(s)\ge c\,s^{-1/2}\widehat m(s)^{5/2}$ at large $s$,
contradicting positivity of $\widehat m^{-3/2}$ after integration.

\emph{Radiation scaling.}
For $h=e^{-2H}$ write $(\rho,3p)=KI_3 h^{-2}(F(h),G(h))$.
Changing variables to $y=e^{-H}e(u)$ in \eqref{mom} gives
\[
 I_3(F,G)=\int_{\sqrt h}^1\Phi(y)
  \big(y^2\sqrt{y^2-h},(y^2-h)^{3/2}\big)\dd y .
\]
Both functions equal one at zero and have bounded first derivatives
near zero. In $F'$ set $v=\sqrt{y^2-h}$ to remove the endpoint singularity.
With a dot denoting differentiation in $\log s$, put
$x=7\widehat C/3$, $y=3s^2\widehat p/a_0$, $b=s^2\widehat\rho/a_0$.
Then
\[
 \dot x=b-x,\qquad \dot y=2y-(3b+y)\frac{3x+y}{2(7-3x)}.
\]
Let $z=s/\varepsilon_c$, $u=\widehat H-H_c$. Thus
$(b,y)=z^2 e^{4u}(F,G)(e^{-2H_c-2u})$.
The regular centre solution converges on bounded $z$-intervals to
the solution with $F=G=1$. Indeed, substitute
$x(z)=z^{-1}\int_0^z b(v)\dd v$ into
$u_z=-(3x+y)/(2z(7-3x))$, $u(0)=0$.
For $|u|\le1$ the right side is $O(z)$ with Lipschitz bound $Cz$
in the supremum norm on $[0,z]$. Integration gives a uniform contraction
near zero. Ordinary continuous dependence then applies wherever the
limiting solution is regular.

\emph{Passage to intermediate scales.}
The limiting orbit has $b=y$, $x\sim z^2/3$, $y\sim z^2$ at zero and
\[
 \dot x=y-x,\qquad \dot y=\frac{y(14-12x-2y)}{7-3x}.
\]
For $0\le x<7/3$, $y>0$ the function
\[
 V=\int_1^x\frac{12(v-1)}{7-3v}\dd v+y-1-\log y
 \quad\text{satisfies}\quad
 \dot V=-\frac{12(x-1)^2+2(y-1)^2}{7-3x}.
\]
Its sublevels are compact in this region and the field points inward
at $x=0$. Hence the orbit continues globally and tends to $(1,1)$,
the only point of zero dissipation.

For the exact system near this point,
$h=(s/\ell)\sqrt{G(h)/y}=O(s/\ell)$ since $G\le1$.
Thus $b=yF(h)/G(h)=y+O(s/\ell)$.
Writing $U=(x-1,y-1)^{\mathsf T}$ gives
$\dot U=LU+O(|U|^2+s/\ell)$, where the limiting linearization has
eigenvalues $(-3\pm i\sqrt{47})/4$.
For any $0<\sigma<3/4$, start at $s_0=Z\varepsilon_c$ with $Z$
large and fixed. By the preceding convergence $|U(s_0)|$ is as small
as required for large $H_c$. In a ball of radius $\eta$, variation of
constants, $\|e^{tL}\|\le C e^{-3t/4}$ for $t\ge0$, and Gronwall give
\[
 |U(s)|\le C_\sigma\big[(s_0/s)^\sigma|U(s_0)|+s/\ell\big],
 \qquad s_0\le s\le d\ell .
\]
Indeed the quadratic term costs at most $C\eta$ in the decay exponent.
Choose $\eta$ with $3/4-C\eta>\sigma$, then $|U(s_0)|$ and $d$ small
enough to exclude exit. In particular $y$ stays positive on this interval.
Hence $\widehat C(s_c)\to3/7$ and
$s_c\widehat A(s_c)\to3/14+1/14=2/7$.
Equations \eqref{onset} and \eqref{growth} give \eqref{eq:shell}.
\end{proof}
\subt{Example.}For $s_c=\ell e^{-H_c}$ the initial inward acceleration
diverges in magnitude while initial compactness tends to $3\alpha^2/7$.
The limits concern derivatives at zero. Trapping would require control
on a positive time interval.

\subsection{A sharp width criterion on contracting fluid slices}
The preceding shell limits concern a family of initial states. One can also test for trapping directly on a sequence of contracting slices without assuming time symmetry. Let $U$ be the fluid four-velocity, $n$ the outward unit radial vector on a slice orthogonal to $U$, $V=U(r)$ and $\Gamma=n(r)>0$. Here $r$ denotes the areal radius on the slice. The spherical mass identity and the no-flux condition give
\[
 2m/r=1+V^2-\Gamma^2,\qquad \partial_r m=4\pi r^2\rho,\qquad
 \theta_\pm=2(V\pm\Gamma)/r,
\]
where $\partial_r=\Gamma^{-1}n$. The mass derivative follows by differentiating $m=r(1-|\nabla r|^2)/2$ in the $n$ direction and using the quotient Einstein equations as in Section~\ref{dil}.

\begin{prop}[Width of the contracting core]\label{width}
On regular fluid balls $0\le r\le b_j$ assume $V\le0$, $\Gamma>0$, $h_j=e^{-2H_j}$, $\alpha_j=h_j(0)\to0$ and $b_j/\alpha_j\to\infty$ in fixed units. Put $L_*=\sqrt{8\pi K I_3}$. If for some $0<L<L_*$ all sufficiently large $j$ satisfy
\[
 h_j(r)\le\alpha_j+Lr\qquad (0\le r\le b_j),
\]
each such ball for large $j$ contains a strictly future trapped sphere. The threshold is sharp among constraint data.
\end{prop}
\begin{proof}
Put $s_j=\min(b_j,\sqrt{\alpha_j}/L_*)$. Then $s_j\to0$, $\alpha_j/s_j\to0$ and $h_j$ tends uniformly to zero on $[0,s_j]$. The density formula above gives
\[
 \frac{2m_j(s_j)}{s_j}\ \ge\
 (L_*^2-o(1))\int_0^1\frac{x^2}{(\alpha_j/s_j+Lx)^2}\dd x .
\]
The right hand side tends to $L_*^2/L^2>1$ by dominated convergence. The expansion signs now follow from $V\le0$.

For sharpness take $2bL_*<1$ and $h=(\alpha^2+L_*^2r^2)^{1/2}$ up to $2b$, for small $\alpha>0$. Multiply $-\tfrac12\log h$ by a smooth nonnegative cutoff equal to one on $[0,b]$, bounded by one and vanishing flatly at $2b$. Use the square of a smooth switch so that the density extends smoothly by zero. The integral formula gives $F(h)<1$ for $h>0$ in the matter. Decreasing the enthalpy in the taper only lowers the density. Thus
\[
  8\pi r^2\rho(r)\le L_*^2r^2/(\alpha^2+L_*^2r^2)<1
\]
and integration yields $2m/r<1$ everywhere. On the fixed ball $[0,b]$ the supremum of $(h(r)-\alpha)/r$ over $r>0$ tends to $L_*$. One can set $V=-\zeta r$ there, $\zeta>0$, and taper it smoothly to zero before $2b$. Set $\Gamma^2=1+V^2-2m/r$, take radial metric coefficient $\Gamma^{-2}$ and prescribe the mixed second fundamental form $\operatorname{diag}(-V',-V/r,-V/r)$ in the convention $-\tfrac12\mathcal L_U g_{\rm space}$. The momentum constraint vanishes by differentiation. In the Hamiltonian constraint the $V$ terms cancel, leaving $4m'/r^2=16\pi\rho$. These are distinct untrapped initial states. The construction asserts no evolution between them.
\end{proof}
\sect{A local time evolution and a numerical check}\label{num}
Choose $\kappa=1/4$, $\chi=1$, $H_*=1/2$ and normalize $K$ so $R_*=1$. For the shape \eqref{exact}, numerical quadrature gives
\[
 K=0.152933946,\qquad w=0.135790534,\qquad
 a=0.173268585,\qquad q=0.012395878 .
\]
The two predictions for $\tau_i/\delta$ in the limit and for $(\tau_\V-\tau_\E)/\delta^3$ are $1.760888069$ and $0.126824068$, respectively. The following check evolves the local equations directly. No time from the asymptotic formula is used to locate a zero.

\Needspace{19\baselineskip}\begin{center}
\pgfplotsset{rarplot/.style={width=.49\linewidth,height=5.1cm,xmin=0,xmax=2,
 axis line style={gray!50},tick style={gray!55},tick label style={font=\footnotesize},
 tick align=outside,xtick={0,.5,1,1.5,2},title style={font=\small\sffamily\color{ink}},
 xlabel={$\sigma=\tau/(R_*\delta)$},grid=major,grid style={gray!18},clip=false,
 legend style={at={(.035,.965)},anchor=north west,draw=none,fill=white,font=\scriptsize}}}
\begin{tikzpicture}
\begin{axis}[rarplot,title={Compactness $2m/R$},ymin=-17,ymax=6,ytick={-15,-10,-5,0,5},
yticklabels={0.985,0.990,0.995,1.000,1.005}]
\addplot[gray,densely dashed,forget plot] coordinates {(0,0)(2,0)};
\addplot[teal,line width=1.2pt,no marks] coordinates {(0.0,-15.62500000) (0.1,-15.57623910) (0.2,-15.42992180) (0.3,-15.18594400) (0.4,-14.84413220) (0.5,-14.40424290) (0.6,-13.86596220) (0.7,-13.22890550) (0.8,-12.49261620) (0.9,-11.65656530) (1.0,-10.72015010) (1.1,-9.68269330) (1.2,-8.54344140) (1.3,-7.30156320) (1.4,-5.95614870) (1.5,-4.50620640) (1.6,-2.95066220) (1.7,-1.28835660) (1.8,0.48195740) (1.9,2.36161680) (2.0,4.35205160)};
\addplot[burnt,only marks,mark=o,mark size=1.45pt,mark repeat=2] coordinates {(0.0,-15.62500000) (0.1,-15.57623950) (0.2,-15.42992750) (0.3,-15.18597300) (0.4,-14.84422400) (0.5,-14.40446720) (0.6,-13.86642780) (0.7,-13.22976870) (0.8,-12.49409010) (0.9,-11.65892870) (1.0,-10.72375670) (1.1,-9.68798070) (1.2,-8.55094090) (1.3,-7.31190920) (1.4,-5.97008850) (1.5,-4.52461070) (1.6,-2.97453470) (1.7,-1.31884520) (1.8,0.44354990) (1.9,2.31382170) (2.0,4.29322240)};
\end{axis}
\end{tikzpicture}\hfill
\begin{tikzpicture}
\begin{axis}[rarplot,title={Radial pressure $P_r/p_*$},ymin=-.5,ymax=4,
ytick={0,1,2,3,4},yticklabels={1.00,1.01,1.02,1.03,1.04}]
\addplot[teal,line width=1.2pt,no marks] coordinates {(0.0,0.00000000) (0.1,0.00871219) (0.2,0.03485685) (0.3,0.07845828) (0.4,0.13955701) (0.5,0.21820995) (0.6,0.31449050) (0.7,0.42848876) (0.8,0.56031168) (0.9,0.71008344) (1.0,0.87794563) (1.1,1.06405773) (1.2,1.26859741) (1.3,1.49176103) (1.4,1.73376414) (1.5,1.99484201) (1.6,2.27525027) (1.7,2.57526555) (1.8,2.89518623) (1.9,3.23533320) (2.0,3.59605077)};
\addlegendentry{Euler}
\addplot[burnt,line width=.85pt,mark=o,mark size=1.45pt,mark repeat=2] coordinates {(0.0,0.00000000) (0.1,-0.00048566) (0.2,-0.00194203) (0.3,-0.00436725) (0.4,-0.00775826) (0.5,-0.01211072) (0.6,-0.01741910) (0.7,-0.02367659) (0.8,-0.03087515) (0.9,-0.03900548) (1.0,-0.04805703) (1.1,-0.05801797) (1.2,-0.06887519) (1.3,-0.08061431) (1.4,-0.09321962) (1.5,-0.10667411) (1.6,-0.12095946) (1.7,-0.13605597) (1.8,-0.15194259) (1.9,-0.16859689) (2.0,-0.18599504)};
\addlegendentry{Vlasov}
\end{axis}
\end{tikzpicture}
\end{center}
\vspace{-2mm}
{\small\noindent\textbf{Figure 1.} At $\delta=1/8$ the compactness curves nearly coincide at this scale. Both pass through one. The radial pressure in the normal frame increases in the fluid and decreases slightly in the collisionless gas. Both panels use the clock at $x=0$.\par}

\begin{center}
\begin{tabular}{@{}rrrrr@{}}
\toprule
& & &\multicolumn{2}{c}{$(\tau_\V-\tau_\E)/\delta^3$}\\
\cmidrule(l){4-5}
$\delta$&$\tau_\E/\delta$&$\tau_\V/\delta$&coarse&fine\\
\midrule
$1/8$   &1.77337572&1.77539763&0.129402246&0.129402246\\
$1/16$  &1.76402883&1.76452677&0.127471573&0.127471573\\
$1/32$  &1.76167436&1.76179837&0.126986102&0.126986101\\
$1/64$  &1.76108471&1.76111568&0.126864586&0.126864586\\
$1/128$ &1.76093723&1.76094498&0.126834198&0.126834198\\
\midrule
Limit &1.76088807&1.76088807&\multicolumn{2}{c}{0.126824068}\\
\bottomrule
\end{tabular}
\end{center}

\subt{Method.}On $-1\leq x\leq 1$ use \eqref{exact} and evolve \eqref{wave}--\eqref{wave2}. For Euler solve \eqref{euler} with a tabulated equation of state. For Vlasov use quadrature in the initial labels $u/u_m$ and the radial direction cosine. Each stream has velocity $v=z/E$, acceleration from \eqref{transport}, conserved $L$ and particle number $n$ per $\dd x\dd\omega$ satisfying $n_t+(nv)_x=0$. Sum the stream energies and stresses with volume weight $n e^{-\lambda}/R^2$. The short-time stream representation presumes no crossing within a single label.

Use centred sixth-order spatial differences and classical fourth-order Runge--Kutta with $\Delta t=\min(0.22\Delta x,\delta/10)$. Refinement changes $\Delta x$ from $1/60$ to $1/120$ and the angular and momentum rules from $12^2$ to $18^2$ nodes. Cubic splines locate the zero of $L_+$ and integrate the lapse. Grid comparison tests consistency without certifying the errors. Appendix~\ref{app:py} gives reproduction instructions.

\subt{Radii and the equal-radius path.}
For each path, interpolate $R,R_t,R_x,\lambda$ in space at $x=\xi t$ on each time level. Interpolate again in time and bracket the first zero of $L_+$ separately in each evolution. Check $L_-<0$ there. For $\xi=1$ integrate $e^{2\lambda}$ to obtain the affine parameter. Write $B_\xi=\Delta s(\xi)/\delta^4$ and $D_{\rm aff}=\Delta\lambda_{\rm aff}/\delta^3$. For the last column a second scalar root search on $[1/2,1]$ recomputes both crossing times for each trial speed.
\begin{center}\small
\begin{tabular*}{.98\linewidth}{@{\extracolsep{\fill}}rrrrrrr@{}}
\toprule
$1/\delta$ & $D_{\rm aff}$ & $B_0$ & $B_{1/2}$ & $B_{3/4}$ & $B_1$ & $\xi_\delta$\\
\midrule
8  &0.162826&$-0.097488$&$-0.035673$&$-0.001440$&0.038828&0.759804\\
16 &0.134211&$-0.095713$&$-0.032632$&$-0.000298$&0.033219&0.752267\\
32 &0.128592&$-0.095267$&$-0.031934$&$-0.000071$&0.032071&0.750557\\
64 &0.127261&$-0.095155$&$-0.031763$&$-0.000018$&0.031796&0.750139\\
\midrule
Limit &0.126824&$-0.095118$&$-0.031706$&0&0.031706&0.750000\\
\bottomrule
\end{tabular*}
\end{center}
The two grids differ by less than $2.1\times10^{-8}$ in each scaled time and radius column and by less than $1.5\times10^{-7}$ in $\xi_\delta$. The refined values of $(\xi_\delta-3/4)/\delta^2$ are $0.627$, $0.580$, $0.570$ and $0.569$. These values are consistent with the rate in Theorem~\ref{pathsThm}. The grids do not extend to null infinity.

\sect{Geometric consequences and open questions}
\subt{The exact cutoff.}Both matter models obey null convergence. Penrose's theorem \cite{Penrose} excludes future null geodesic completeness for a globally hyperbolic $C^2$ spacetime with the given noncompact Cauchy surface, null convergence and one of the strictly trapped spheres constructed here. This conclusion specifies neither the location of a curvature singularity nor the time of formation of an event horizon.

\subt{Open problems.}Smooth kinetic approximations lead to Theorem~\ref{smoothth}. Extending that global argument to Lipschitz cutoffs requires a suitable continuation theorem. Fluid shocks pose a separate problem. A third question is whether the growth in \eqref{growth} persists long enough for small dilations to produce trapping. The present time estimates use an initial compactness deficit tending to zero. They give no critical mass for an astrophysical halo.

\section*{Declarations}
\noindent\textbf{Funding and competing interests.} The authors received no specific funding for this work and declare no competing interests.

\smallskip\noindent\textbf{Data and code.} All numerical data are generated from the equations above. Appendix~\ref{app:py} describes the accompanying Python programs. The Lean source is identified in Appendix~\ref{app:taylor}.

\smallskip\noindent\textbf{Use of generative AI.} The authors used OpenAI ChatGPT, including GPT-6.3 Astra in the original work, for mathematical derivations, Taylor estimates, the Lean formalization, numerical implementation and manuscript preparation. ChatGPT also assisted in developing and checking the extended arguments and computational tests in this revision. The authors are responsible for the mathematical statements, proofs and interpretation.
\begingroup
\renewcommand{\refname}{\color{ink}References}

\endgroup

\appendix
\renewcommand{\thesection}{\Alph{section}}
\renewcommand{\thesubsection}{\Alph{section}.\arabic{subsection}}
\sect{Reproducing the numerical experiments}\label{app:py}
The accompanying source files use Python~3, NumPy and SciPy. The reported tests used Python 3.12.16, NumPy 2.3.5 and SciPy 1.17.0. Run the following in the directory containing the three programs.
\begin{verbatim}
python3 rar_evolution.py --constraints
python3 rar_evolution.py --fine --constraints
python3 rar_evolution.py --fine --trace > trace.csv
python3 crossing_check.py --refine
python3 moment_check.py
\end{verbatim}
The first two runs reproduce the time comparison in Section~\ref{num} and send constraint residuals to standard error. The third gives Figure~1, including both values of $2m/R$ and $P_r/p_*$ at successive values of $\sigma$. The fourth adds spatial interpolation, affine time and the scalar search for $\xi_\delta$. The tabulated limiting values are evaluated independently of the numerical evolution.

\subt{Constraint test.}Write $D_\pm=\partial_t\pm\partial_x$. The monitor evaluates the unused null equations at $x=0$ at full time steps through the evolution,
\[
 D_\pm^2R-2(D_\pm\lambda)(D_\pm R)+4\pi R\,T(D_\pm,D_\pm).
\]
In the first two runs, the maximum absolute residual over both signs, both models and all five values of $\delta$ was below $1.4\times10^{-12}$ and $1.2\times10^{-13}$, respectively. The separate path code had maximum residuals below $2.4\times10^{-12}$ and $2.0\times10^{-13}$. Roundoff in the differences can vary across platforms.

\subt{Moment test.}The last program checks \eqref{match} for $H=0.40,0.50,0.65$ using bumps of half-width $0.10$ centred at $u=0.25,0.55,0.85$, with the correction fully switched on. One can choose the lower switch threshold $0.35$ and upper threshold $0.40$ for this test. For each of $\varepsilon=10^{-3},5\times10^{-4},2.5\times10^{-4}$ it solves the three moment equations by quadrature in $u$ and checks them by independent quadrature in $v=u/e(u)$. The largest relative discrepancy over the nine cases was below $1.6\times10^{-14}$. This tests the initial moment construction alone.

\subt{Formal scope.}The new error rates, the radius and shell comparisons, the example with reversed ordering and the Bondi mass estimates are proved analytically. The earlier Lean proof is restricted to the results described at the end of Appendix~\ref{app:taylor}.
\setcounter{equation}{0}\renewcommand{\theequation}{B.\arabic{equation}}\renewcommand{\theHequation}{B.\arabic{equation}}
\sect{Uniform estimates near the distinguished sphere}\label{app:taylor}
\subsection{Local data and the moving boundary in momentum space}
We give the local argument underlying Sections~\ref{sec:local}--\ref{sec:first}. Set $R_*=1$ throughout this appendix. Fix $X>0$ independently of $\delta$. All constants may depend on $X$, the fixed shape and the microscopic parameters. We seek a common $T>0$ and bounds on $|x|\le X$, $|t|\le T$. This assertion concerns the positive-density region. The completion at the centre and the vacuum end is a separate part of Lemma~\ref{local}.

\subt{A fixed neighbourhood.}On $|x|\le X+2$ the initial radius solves
\[
 r''=-\tfrac12 r_\delta B'(r/r_\delta),\qquad
 r(0)=r_\delta=\sqrt{1-\delta^2},\qquad r'(0)=\delta .
\]
At $\delta=0$ the solution is $r=1$. The right-hand side is smooth on a fixed neighbourhood of $(r,\delta)=(1,0)$. Continuous dependence on this finite interval keeps $r$ in that neighbourhood for all small $\delta$. Differentiating the ordinary differential equation gives $r=1+O(\delta)$ in every fixed $C^m$ norm there. Since $\rho_H(H_*)>0$, the initial enthalpy $H_0$ lies in a fixed compact subinterval of $(0,\infty)$ and $H_0-H_*=O(\delta)$ with the same derivatives. Thus $u_m(H_0)$ is bounded above and separated from zero. The same compactness gives $0<c_-\le\sqrt a\le c_+<1$ for the fluid.

\subt{A uniform integration domain.}Keep the initial radius $r(x)$ in the momentum coordinates at later times. Write
\[
 z=u\mu,\qquad L=r(x)^2u^2(1-\mu^2),\qquad
 \dd L\,\dd z=2r(x)^2u^2\dd u\,\dd\mu,\quad -1\le\mu\le1.
\]
Let $Y^\sharp(t,x,u,\mu)$ denote $Y$ after this substitution. Initially it is $e^{-H_0}\sqrt{1+u^2}$. Choose $0<u_-<\inf u_m$ and $u_+>\sup u_m$ with strict margins. On $[u_-,u_+]$ its initial $u$-derivative is uniformly positive. On $[0,u_-]$ the initial value lies strictly below one, and above $u_+$ it lies strictly above one, with uniform margins. These properties persist under a sufficiently small $C^1$ change on a fixed momentum box containing the support. Hence there is exactly one boundary $u_b(t,x,\mu)$, with $Y^\sharp_u\ge c_0>0$ there.

For any spatial derivative $D^\alpha$ in $(x,\mu)$ of order $1\le |\alpha|\le m$, differentiating $Y^\sharp(t,x,u_b,\mu)=1$ isolates $Y^\sharp_u D^\alpha u_b$. The remaining terms involve derivatives of $Y^\sharp$ of order at most $|\alpha|$ and strictly lower derivatives of $u_b$. Induction therefore bounds $u_b$ in $C^m$ on each bounded $C^m$ set of $Y$, uniformly in $\delta$. An identical argument permits mixed time derivatives whenever the corresponding derivatives of $Y$ are available.

In every moment set $u=u_b v$, $0\le v\le1$. The transformed integrand is a smooth weight times the interior formula for $\Phi(Y^\sharp)$, smooth up to $v=1$. All derivatives land on smooth factors on a fixed rectangle. For example, writing $E_R=\sqrt{1+z^2+L/R^2}$ with $u=u_bv$, the energy component is
\[
 \cE=\frac{Kr^2}{2R^2}\int_{-1}^1\int_0^1
 u_b^3 v^2 E_R\,\Phi_{\rm in}(Y^\sharp(t,x,u_b v,\mu))\dd v\dd\mu .
\]
Here $\Phi_{\rm in}$ is the smooth interior expression continued to the endpoint. The radial and angular pressure weights are obtained by replacing $E_R$ as in \eqref{stress}. This proves an order-$m$ bound for the moments without using an order-$(m+1)$ derivative of $Y$.

\subsection{Uniform time of existence on the positive-density patch}
Let $W$ consist of $R,\lambda$ and their first null derivatives. Write $U=(W,Y)$ in the kinetic case. In the fluid case take $U=(W,\eta+\zeta,\eta-\zeta)$ as in Section~\ref{sec:local}. In either case the reduced system has the form
\[
 (\partial_t+b_i[U]\cdot\nabla)U_i=S_i[U] .
\]
The wave speeds are $0,\pm1$, and all material speeds in $x$ have absolute value at most one. For $Y$, the gradient includes $z,L$ and the $L$ speed is zero. The sources for $W$ are algebraic in $W$ and the moments. For the fluid, division by $1\pm v_f\sqrt a$ is harmless on a small neighbourhood of the initial range. The fixed positive lower bounds on $R$ and $H$ here also avoid the coordinate centre and the fluid vacuum.

Work on $|x|\le X+2-|t|$ for $|t|<1$. On a bounded metric set, $|\dot z|\le C(1+|z|)$ for bounded $L$. Choose an enlarged momentum box with a fixed margin about the initial support. Gronwall's inequality keeps the transported support strictly inside it after decreasing $T$. One may truncate the $z$ speed smoothly in a further margin to have a fixed box for the iteration. The truncation never acts on an occupied characteristic. No boundary condition is needed at $L=0$.

\subt{Preservation of bounds.}Use $m=7$. Norms at time $t$ below are spatial $C^m$ norms, including momentum derivatives for $Y$. In a ball of radius $M$ that stays in the $C^1$ neighbourhood of the previous subsection, the chain rule gives
\[
 \|b[U]\|_m+\|S[U]\|_m\le C_M,\qquad
 \|b[U]-b[V]\|_0+\|S[U]-S[V]\|_0\le C_M\|U-V\|_0.
\]
The second estimate follows in the original momentum variables from Lipschitz continuity of $\Phi$ on the relevant compact range. Freeze the coefficients and sources at $U^n$, starting with the time-independent initial data. Commuting $D^\alpha$ with transport gives terms
$D^\beta b[U^n]\cdot\nabla D^{\alpha-\beta}U^{n+1}$ with $0<|\beta|\le|\alpha|$. Thus the highest order on the new iterate is $m$. Integration on characteristics gives, for $t\ge0$,
\[
 \|U^{n+1}(t)\|_m\le(C_0+C_Mt)e^{C_Mt},\qquad
 \|U^{n+1}(t)-U_0\|_1\le C'_M t .
\]
The second bound uses the equation and the order-two spatial bound. Take $M>2(C_0+1)$, then choose $T$ small to preserve both the ball and the required margins. All choices are independent of $\delta$.

\subt{Passage to the limit.}The difference equation has the extra source $(b[U^{n-1}]-b[U^n])\cdot\nabla U^n$. The sup norm of successive differences contracts by $C''_MT<1$ after reducing $T$. Spatial interpolation on a smaller patch gives convergence through order six. The equation gives the first time derivative through spatial order five. Differentiating successively, including the boundary identity in the previous subsection, gives mixed derivatives through total order six. For clarity, if $e_n$ is the sup norm of $U^{n+1}-U^n$ up to time $T$, the interpolation bound for a spatial derivative of order $1\le j\le6$ is $C(e_n+e_n^{1-j/7}M^{j/7})$. Its sum converges since $e_n$ decays geometrically. The time differentiations are then made on the limit equation. Each time derivative costs at most one available spatial derivative. The same difference estimate gives uniqueness and the construction applies backwards in time.

\subt{Compatibility of the wave variables.}For either metric unknown $f$, let $p_\pm$ be its two null derivatives in the first-order system. With $f_t=(p_++p_-)/2$ and $(\partial_t\mp\partial_x)p_\pm=S_f$, the quantity $f_x-(p_+-p_-)/2$ has zero time derivative and vanishes initially. Thus the limit solves the reduced second-order equations. The angular component and the radial trace are precisely the two wave equations used here. The remaining Einstein constraints are the ones discussed in Section~4.

\subsection{Taylor inequalities and the clock}\label{app:jets}
Write $n=e^\lambda$, $P=R_t$, $Q=R_x$ and $L_\pm=P\pm Q$. Uniqueness under time reversal makes $P$ odd and $Q,n$ even. At the observer the initial derivatives are
\[
\begin{array}{c|rrrr}
 & f(0)&f'(0)&f''(0)&f'''(0)\\ \hline
 P&0&-r_\delta A&0&J_i(0)\\
 Q&\delta&0&-A'_\delta(0)&0\\
 n&1&0&(1-w)/2&0
\end{array}
\]
Here primes in the table denote time derivatives, except for $A'_\delta$, the spatial derivative. To check the spatial coefficient, set $\pi_0(s)=p_0(r_\delta s)/\rho_*$. Then
\[
 A_\delta(x)=\tfrac12 r_\delta\{B(s)/s+s\pi_0(s)\},\qquad
 A'_\delta(0)=\tfrac\delta2\{-1+w+a d'(1)\}.
\]
Indeed $s_x(0)=\delta/r_\delta$, $B'(1)=0$ and $\pi_0'(1)=a d'(1)$. Also $r_{xx}(0)=0$, so \eqref{wave2} gives $n_{tt}(0,0)=A-w$.

\subt{Two different remainder estimates.}Let $T_3 f$ be the cubic time polynomial at zero. If $|f^{(4)}|\le M$ on $[0,T]$, successive integrations give
\begin{equation}\label{eq:taylorbounds}
 |f(t)-T_3 f(t)|\le Mt^4/24,\qquad
 |f'(t)-(T_3 f)'(t)|\le Mt^3/6.
\end{equation}
Apply these inequalities to $L_\pm$ and the clock $C(t)=\int_0^t n(v,0)\dd v$. For the null factors the required bound is on $R_{ttttt}$ and $R_{xtttt}$, and for the clock it is on $n_{ttt}$. The second inequality follows by expanding $f'$ directly. Differentiating a bounded normalized remainder would require additional justification.

Put $G=-A'_\delta(0)/\delta$, $k=(1-w)/2$ and $B_\delta=A/(1+r_\delta)$. For $0\le u\le4$, uniformly in $u$,
\begin{align*}
 L_{+,i}(\delta u,0)&=\delta(1-Au)+\delta^3
  \{B_\delta u+Gu^2/2+J_i(0)u^3/6\}+O(\delta^4),\\
 \partial_tL_{+,i}(\delta u,0)&=-A+O(\delta^2),\qquad
 C_i(\delta u)=\delta u+k\delta^3 u^3/6+O(\delta^4).
\end{align*}
\subt{A common window.}For explicit constants let $J_{\max}$ bound $|J_i(0)|$ in both models, and take $M$ to bound $|\partial_t^4 L_{\pm,i}|$. If $\delta<1$ and $4\delta\le T$, the two bounds in \eqref{eq:taylorbounds} imply for $0\le t\le4\delta$ that
\begin{align*}
 |L_{\pm,i}(t,0)\mp\delta+At|&\le C_0\delta^3,&
 C_0&=4A+8|G|+64J_{\max}/6+256M/24,\\
 |\partial_t L_{\pm,i}(t,0)+A|&\le C_1\delta^2,&
 C_1&=A+4|G|+8J_{\max}+64M/6 .
\end{align*}
Choose $\delta$ so that $C_1\delta^2<A/2$ and $C_0\delta^2<\min(1,3A-1)$. Both null factors are strictly decreasing. The outgoing factor changes sign before $3\delta$, and the ingoing factor stays negative. At the unique outgoing zero, $|u_i-1/A|\le C_0\delta^2/A$. At this zero the ingoing value is $-2\delta+O(\delta^3)$. Finally, $R_t=(L_++L_-)/2=-At+O(\delta^3)$, whence
\[
 R(0,0)-R(t_i,0)=At_i^2/2+O(\delta^4)=\delta^2/(1+w)+O(\delta^4).
\]

\subsection{The coefficient at the two crossings}
Only the initial coefficients must converge as $\delta\downarrow0$. At $t=0$ one may compute each fixed time derivative recursively from the transport and wave equations. At each step the right side uses spatial derivatives of already computed coefficients. The moving boundary is determined by the differentiated identity on Section~\ref{app:taylor}.1. Its denominator is bounded away from zero. These finite operations preserve convergence in the required spatial norms because the initial data converge smoothly on every fixed patch. In particular $J_i(x)$ converges there uniformly to a constant $J_i^0$, computed on the homogeneous initial data of Section~\ref{sec:compare}.

Substituting $u_i$ into the outgoing equation, then integrating the lapse, gives
\[
 \tau_i=\frac{\delta}{A}+\delta^3
 \left(\frac{1}{2A}+\frac{G}{2A^3}
       +\frac{J_i^0}{6A^4}+\frac{k}{6A^3}\right)+o(\delta^3).
\]
To see the substitution explicitly, put $P_{i,\delta}(u)=B_\delta u+Gu^2/2+J_i(0)u^3/6$. The zero equation gives
\[
 \frac{u_i-1/A}{\delta^2}=\frac{P_{i,\delta}(u_i)}{A}+O(\delta).
\]
The derivatives of these polynomials are uniformly bounded on $[0,4]$. Evaluating at $1/A$ changes the right side by $O(\delta^2)$, and $B_\delta\to A/2$. Only the limiting value of $J_i(0)$ remains to be taken. The geometric and clock terms are common. Inserting $J_\V^0-J_\E^0=\cD/4$ from \eqref{jump} yields $\cD/(24A^4)=2\cD/[3(1+w)^4]$ as in \eqref{delay}. The factor $R_*$ restores physical length units.

\subt{Spatial derivatives and the earliest slice.}For the minimization in Section~\ref{sec:first}, put $F_i(u,x)=L_{+,i}(\delta u,x)/\delta$ and choose $U>\max_{|x|\le X}\cosh(\beta x)/A+1$. The initial ordinary differential equation and its first variation give, on $[0,U]\times[-X,X]$,
\[
 F_i=\cosh(\beta x)-Au+O_{C^2}(\delta).
\]
For the spatial derivatives through order two, expand $L_+$ only through its linear term in $t$, with an $O(t^2)$ remainder in $C_x^2$. For the mixed derivative use $\partial_u F_i=\partial_tL_{+,i}(\delta u,x)$, and for the second time derivative use $\partial_u^2F_i=\delta\partial_t^2L_{+,i}$. This avoids taking two spatial derivatives of the fourth-order remainder. Implicit differentiation, with $|\partial_u F_i|\ge A/2$, now gives the claimed $C^2$ root estimate. On $|x|\le C'\delta$ the roots satisfy $u_i=1/A+O(\delta)$. Subtraction at a common time cancels the shared initial terms. Applying the mean value theorem to the outgoing factor of the other evolution gives the same cubic delay uniformly there. The clocks have the same quadratic lapse coefficient at the observer, so this comparison also holds after the clock conversion.

\subt{Formal verification.}The theorem
\texttt{RAR.Taylor.metric\_collapse} derives the observer conclusions from time-derivative bounds, initial data and the limiting field identities. The estimates in \eqref{eq:taylorbounds} and the root comparison are proved in Lean. The local construction on the first two subsections, propagation of the Einstein constraints and identification of the limiting geometric terms with those of actual developments remain analytical arguments in the manuscript. A formal proof of the complete Cauchy problem would require these additional steps.

\par\medskip\noindent\textbf{\color{teal}Lean source on GitHub}\par
\noindent\href{https://github.com/stanczr-star/King/blob/3af48f42a7788107f62cd7c196e4c982f278890a/RAR_Collapse_Taylor.lean}{\texttt{stanczr-star/King} at revision \texttt{3af48f4}, file \texttt{RAR\_Collapse\_Taylor.lean}.}
\end{document}